\documentclass[10pt,aps,prd,nofootinbib,superscriptaddress,tightenlines,twocolumn,floatfix]{revtex4-2}
\usepackage{amssymb,amsmath,bm}
\usepackage{silence}
\usepackage[colorlinks,allcolors=blue]{hyperref}
\usepackage{graphicx}
\usepackage{dcolumn}
\usepackage{xcolor}
\usepackage{orcidlink}
\graphicspath{{figures/}{./}}
\newcommand{\hd}[1]{\bm{\mathrm{#1}}}
\newcommand{\safeincludegraphics}[2][]{\includegraphics[#1]{#2}}
\newcommand{\EMU}{Physics Department, Eastern Mediterranean University, Famagusta 99628, North Cyprus via Mersin 10, Turkey}
\newcommand{\wt}{\tilde{\omega}}

\begin{document}

\title{Scalar clouds on Landau levels: charged rotating G\"odel black holes in five-dimensional supergravity}

\author{\.{I}zzet Sakall{\i}\,\orcidlink{0000-0001-7827-9476}}
\email[Email: ]{izzet.sakalli@emu.edu.tr}
\affiliation{\EMU}

\author{Canisius Bernard\,\orcidlink{0000-0001-9444-8110}}
\email[Email: ]{canisius.bernard@usask.ca}
\affiliation{Department of Physics and Engineering Physics, University of Saskatchewan, Saskatoon SK S7N 5E2, Canada}

\begin{abstract}
Rotating black holes in a G\"odel universe suffer a superradiant instability, because the rotation of the universe confines scalar waves as a reflecting box does. Its boundary consists of stationary bound states, the scalar clouds, located so far only numerically and for neutral fields. We study charged massive scalar clouds around the charged rotating G\"odel black hole of five-dimensional minimal supergravity. The radial equation is cast in an exact form whose horizon limit gives the synchronization frequency in closed form, with a Chern-Simons-dressed electric potential. In the far region the field obeys a Landau problem in which the gravitomagnetic field of the universe and the magnetic part of the gauge potential add up, and the clouds sit where the synchronization frequency meets a Landau level. This yields an algebraic estimate of every existence line, which we test against two independent numerical schemes and against the published thresholds, reproduced to five digits. Landau degeneracy makes the nodeless lines accumulate at two universal values of the horizon angular velocity, so that only a finite window of co-rotating holes carries no marginal mode. At a critical ratio of frequency to charge the two magnetic effects cancel, the confinement disappears, and clouds survive only above a mass set by the charge.
\end{abstract}

\maketitle

\section{Introduction}\label{isec1}

A bosonic wave scattered by a rotating or charged black hole can leave with more energy than it brought, provided its frequency lies below a threshold fixed by the angular velocity and the electric potential of the horizon. If the amplified wave is sent back, the process repeats and the field grows. The mirror can be a mass term, a material wall, or the geometry itself, and the last case is the one realized in anti-de Sitter space and in rotating universes of the G\"odel type~\cite{Wang2016,Konoplya2011}. Exactly at the threshold the field neither grows nor decays. It forms a stationary bound state that is regular on the horizon, a scalar cloud, and the set of black holes that support such a state is a line in parameter space called an existence line~\cite{Hod2014,Benone2014}.

Clouds have been mapped in detail for the Kerr-Newman family. Charged massive fields bind to those holes along existence lines that depend on the node number and on the azimuthal index, and compact analytic formulas are available in the near-extremal and weak-coupling regimes~\cite{Hod2014,Benone2014,Huang2016,Huang2018}. The same construction has been carried to Kerr-Sen holes~\cite{Huang2017}, to Reissner-Nordstr\"om holes with marginal scalar and Proca states~\cite{Sampaio2014,Garcia2021}, to holes in a mirror cavity~\cite{Li2015}, to magnetized backgrounds~\cite{Santos2021,Siahaan2025,Xu2026}, and to regular charged holes~\cite{Dolan2024}. Recent work has refined the Kerr-Newman picture with spin-induced clouds and a full scan of the parameter space~\cite{Guo2024,Guo2025,Garcia2023}, and has bounded how short stationary charged hair can be~\cite{Hod2014b,Hod2015,Hod2022,Hod2024,Hod2025}. Clouds also matter because they are the linear seeds of hairy black holes~\cite{Santos2020}. In five dimensions the situation is different: an asymptotically flat Myers-Perry hole has no linear clouds, and its scalar hair appears only at the nonlinear level, separated from the vacuum family by a mass gap~\cite{Brihaye2014}. An analog system with standing sound waves shows that a box is enough to produce clouds without any mass term~\cite{Benone2015}.

A rotating universe supplies such a box in five dimensions. The G\"odel-type solutions of minimal supergravity are supersymmetric, carry closed timelike curves at large radius, and admit a holographic interpretation of their chronology horizon~\cite{Herdeiro2003,Boyda2003}. Their geodesics and wave equations are those of a charged particle in a magnetic field, the Landau problem~\cite{Drukker2004}. Black holes can be immersed in these universes: rotating neutral holes~\cite{Brecher2003}, holes with a cosmological constant~\cite{Behrndt2004}, and the general nonextremal rotating charged solution found by Wu~\cite{Wu2008}, whose thermodynamics and Hawking fluxes are known~\cite{Klemm2005,Wu2011,Kerner2007}. Scalar perturbations of the static member were studied first in the slow-rotation limit~\cite{Konoplya2005} and then exactly, with the result that the spectrum resembles that of anti-de Sitter holes~\cite{Konoplya2011b}. Greybody factors and superradiant windows were computed for the rotating and for the rotating charged cases~\cite{Chen2008,Li2009}, and quasinormal modes for the squashed Kaluza-Klein relatives~\cite{He2009}. The decisive step was taken in Ref.~\cite{Konoplya2011}: with Dirichlet conditions in the far region the charged Myers-Perry hole in the G\"odel universe is superradiantly unstable, and the unstable region of the parameter space was drawn from a numerical search for neutral scalar modes. A matched-asymptotics treatment of the neutral rotating case supports that conclusion analytically~\cite{Li2013}.

Three questions were left open by that body of work. The first concerns the threshold itself. The edge of the unstable region is the place where a mode has a real frequency equal to the superradiant bound, so it is an existence line of clouds, yet no formula for it is known and its dependence on the azimuthal index has only been sampled for one family of modes. The second concerns charge. The background carries a gauge potential with a magnetic part that grows with radius, and it is present even when the hole is neutral, so a charged field feels the universe in a way a neutral field does not. The third concerns mass: in a confining universe a cloud does not need a mass, and the role left for the mass term has to be identified.

We answer these questions for the Wu solution. The route is a framework transfer: the cloud construction developed for Kerr-Newman holes~\cite{Hod2014,Benone2014} is carried to a background whose far region is a Landau problem. The synchronization condition at the horizon is universal, while the quantization in the far region carries the new physics. Their combination gives one algebraic condition for every existence line. We check it against two independent numerical schemes and against the thresholds tabulated in Ref.~\cite{Konoplya2011}. Along the way we find that Landau degeneracy drives the nodeless thresholds of high azimuthal index to two accumulation values of the horizon angular velocity, which enlarges the domain in which marginal modes exist, and that a charged field loses its confinement at a critical ratio of frequency to charge. The gap this paper closes is therefore a technical one: the instability boundary of G\"odel black holes has been known only as a numerical curve for neutral fields of one mode family, with no analytic condition, no account of the charge coupling, and no statement about which part of it is universal.

The paper is organized as follows. Section~\ref{isec2} fixes the background, the conventions and the horizon quantities. Section~\ref{isec3} separates the charged Klein-Gordon equation and derives the exact radial equation and the synchronization frequency. Section~\ref{isec4} treats the far region as a Landau problem and obtains the existence condition. Section~\ref{isec5} describes the numerical schemes and reproduces the published benchmarks. Section~\ref{isec6} presents the existence lines, the accumulation of thresholds, the effect of the charges and the structure of the clouds. Section~\ref{isec7} places the results on physical scales, and Sec.~\ref{isec8} gives our conclusions.

\section{Background and conventions}\label{isec2}

We work with signature $(-,+,+,+,+)$ and units $G=c=\hbar=1$. The bosonic sector of five-dimensional minimal supergravity consists of the metric and a one-form potential, and its field equations are $R_{\mu\nu}=2(F_{\mu\alpha}F_{\nu}{}^{\alpha}-g_{\mu\nu}F^2/6)$ together with a Maxwell equation sourced by the Chern-Simons term $\epsilon^{\alpha\beta\gamma\delta\nu}F_{\alpha\beta}F_{\gamma\delta}$ with a coefficient of magnitude $1/(2\sqrt{3})$~\cite{Wu2008,Konoplya2011}. In Euler coordinates $(t,r,\theta,\phi,\psi)$ the rotating charged G\"odel black hole with equal angular momenta reads~\cite{Wu2008}
\begin{align}
ds^2=&-f\,dt^2-2g\,\sigma_3\,dt+h\,\sigma_3^2+\frac{dr^2}{V}\nonumber\\
&+\frac{r^2}{4}\left(d\theta^2+\sin^2\theta\,d\psi^2+\sigma_3^2\right),\label{metric}
\end{align}
\begin{equation}
A=B\,dt+C\,\sigma_3,\qquad \sigma_3=d\phi+\cos\theta\,d\psi,\label{gauge}
\end{equation}
with $0\le\theta\le\pi$, $0\le\psi<2\pi$ and $0\le\phi<4\pi$. The metric functions are
\begin{align}
f&=1-\frac{2m}{r^2}+\frac{q^2}{r^4},\label{ffun}\\
g&=jr^2+3jq+\frac{(2m-q)a}{2r^2}-\frac{q^2a}{2r^4},\label{gfun}\\
h&=-j^2r^2\left(r^2+2m+6q\right)+3jqa+\frac{(m-q)a^2}{2r^2}-\frac{q^2a^2}{4r^4},\label{hfun}\\
V&=1-\frac{2m}{r^2}+\frac{8j(m+q)\left[a+2j(m+2q)\right]}{r^2}\nonumber\\
&\quad+\frac{2(m-q)a^2+q^2\left[1-16ja-8j^2(m+3q)\right]}{r^4},\label{Vfun}
\end{align}
and the gauge functions are
\begin{equation}
B=\frac{\sqrt{3}\,q}{2r^2},\qquad C=\frac{\sqrt{3}}{2}\left(jr^2+2jq-\frac{qa}{2r^2}\right).\label{BC}
\end{equation}
Here $m$, $q$ and $a$ are the mass, charge and rotation parameters and $j$ sets the rotation of the universe. For $q=a=0$ the solution is the static hole in the G\"odel universe, for $j=0$ it is the charged Myers-Perry hole with equal spins, and for $m=q=a=0$ it is the supersymmetric G\"odel universe itself. We have verified by direct substitution that Eqs.~\eqref{metric}--\eqref{BC} solve the field equations, with the Chern-Simons coefficient entering as stated.

Two identities organize everything that follows. The first is
\begin{equation}
r^2V=r^2f+4\left(g^2+fh\right),\label{Videntity}
\end{equation}
which gives $\sqrt{-\det g_{\mu\nu}}=r^3\sin\theta/8$. The second is that $r^4V$ is a quadratic polynomial in $u\equiv r^2$,
\begin{equation}
u^2V=(u-u_+)(u-u_-),\label{Delta}
\end{equation}
so the hole has exactly two horizons, at $r_\pm^2=u_\pm$, whenever the roots are real and positive. The Killing field that generates the outer horizon is $\partial_t+\Omega_H\partial_\phi$ with
\begin{equation}
\Omega_H=\frac{4g(r_+)}{r_+^2+4h(r_+)},\label{OmegaH}
\end{equation}
and the co-rotating electric potential on the horizon is
\begin{equation}
\Phi_H=-\left[B(r_+)+\Omega_HC(r_+)\right].\label{PhiH}
\end{equation}
The combination $r^2+4h$ is four times the norm of $\partial_\phi$. It is positive near the hole and negative at large radius, where $\partial_\phi$ is timelike and closed timelike curves appear. We call a horizon regular when $r_+^2+4h(r_+)>0$, and we restrict to such holes.

\begin{figure*}[t]
\centering
\safeincludegraphics[width=0.98\textwidth]{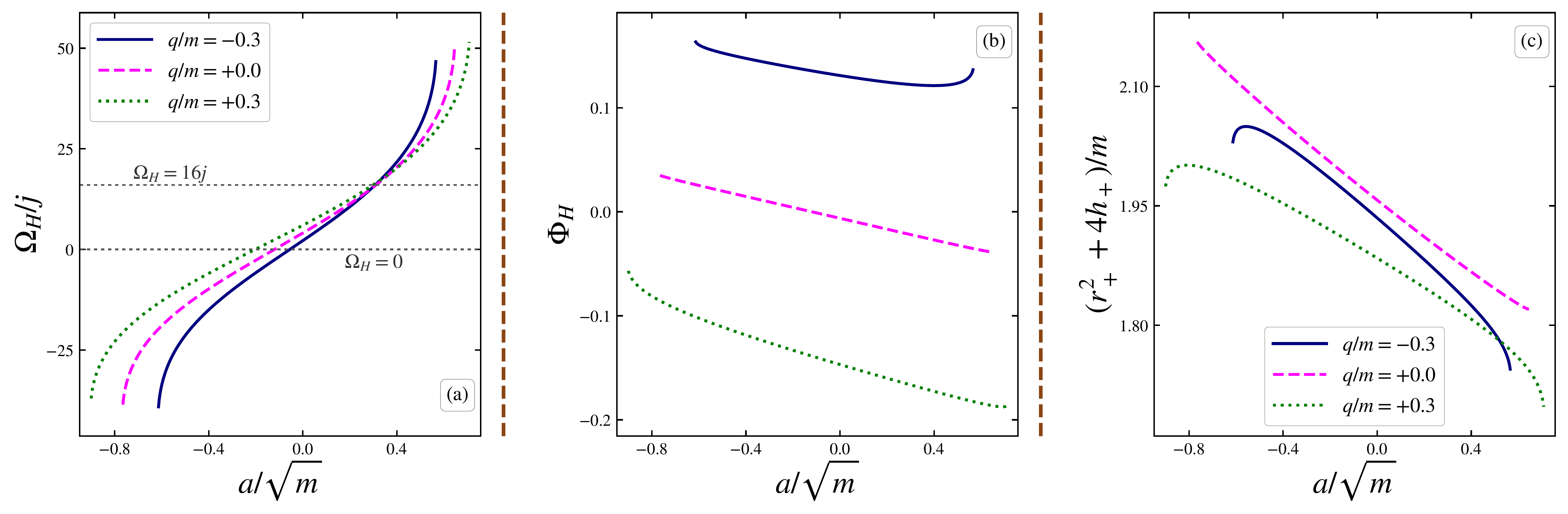}
\caption{Horizon quantities of the charged rotating G\"odel black hole as functions of the rotation parameter for $j\sqrt{m}=0.03$ and three charges. (a) Angular velocity in units of $j$; the dotted levels mark the two accumulation values derived in Sec.~\ref{isec4}. (b) Co-rotating electric potential, which is nonzero for the neutral hole because of the gauge field of the universe. (c) Four times the norm of the azimuthal Killing field on the horizon, whose positivity defines a regular horizon. Each curve ends where the horizon ceases to be regular or to exist.}
\label{fig:horizon}
\end{figure*}

Figure~\ref{fig:horizon} shows the three horizon quantities for $j\sqrt{m}=0.03$, the value used for most of the numerical work below. The rotation of the universe drags the horizon even when $a=0$, where $\Omega_H\simeq4.06\,j$, so the horizon is at rest only for a slightly negative rotation parameter, $a\simeq-0.12\sqrt{m}$ for $q=0$. We call a hole co-rotating when $\Omega_H$ and $j$ have the same sign and counter-rotating otherwise. The potential $\Phi_H$ does not vanish for a neutral hole: the term $\Omega_HC$ survives at $q=0$ because the universe carries its own gauge field.

\section{Charged scalar field and the synchronization frequency}\label{isec3}

A scalar field of mass $\mu$ and charge $e$ obeys $(\nabla_\mu-ieA_\mu)(\nabla^\mu-ieA^\mu)\Phi=\mu^2\Phi$. The background has the Killing fields $\partial_t$, $\partial_\phi$ and $\partial_\psi$, so we write
\begin{equation}
\Phi=e^{-i\omega t+in\phi+ik\psi}R(r)S(\theta).\label{ansatz}
\end{equation}
The angular function satisfies
\begin{equation}
\frac{1}{\sin\theta}\frac{d}{d\theta}\left(\sin\theta\frac{dS}{d\theta}\right)-\frac{(k-n\cos\theta)^2}{\sin^2\theta}S+\lambda S=0,\label{angular}
\end{equation}
whose regular solutions are
\begin{equation}
S=\sin^{|k-n|}\!\frac{\theta}{2}\,\cos^{|k+n|}\!\frac{\theta}{2}\,P^{(|k-n|,|k+n|)}_{\ell-\max(|k|,|n|)}(\cos\theta),\label{Ssol}
\end{equation}
with Jacobi polynomials $P^{(\alpha,\beta)}_d$ and
\begin{equation}
\lambda=\ell(\ell+1)-n^2,\qquad \ell\ge\max(|n|,|k|).\label{lambda}
\end{equation}
The index $k$ enters the radial problem only through the bound on $\ell$. The radial function obeys
\begin{equation}
\frac{1}{r}\frac{d}{dr}\left(\frac{r^3V}{4}\frac{dR}{dr}\right)+\left[\frac{P}{4V}-\frac{\mu^2r^2}{4}-\lambda\right]R=0,\label{radial}
\end{equation}
where
\begin{equation}
P=\left(r^2+4h\right)X^2-8g\,XY-4f\,Y^2,\label{Pdef}
\end{equation}
\begin{equation}
X=\omega+eB,\qquad Y=n-eC.\label{XY}
\end{equation}
For $e=0$ this is the equation of Ref.~\cite{Konoplya2011} after the change of radial function used there.

The function $P$ controls both ends of the problem, and Eq.~\eqref{Videntity} allows it to be written in a form that makes the horizon behavior transparent. Define the local angular velocity and potential
\begin{equation}
\Omega(r)=\frac{4g}{r^2+4h},\qquad \Phi_e(r)=-\left[B+\Omega(r)C\right],\label{local}
\end{equation}
and the local synchronization frequency $\omega_s(r)=n\Omega(r)+e\Phi_e(r)$. Then
\begin{equation}
P=\left(r^2+4h\right)\left[\omega-\omega_s(r)\right]^2-\frac{4r^2V}{r^2+4h}\left(n-eC\right)^2.\label{Pexact}
\end{equation}
This identity is exact. Its second term vanishes on the horizon, so $P(r_+)$ is a perfect square, and the ingoing and outgoing behaviors $R\sim(r^2-r_+^2)^{\pm i\varsigma}$ have $\varsigma\propto\omega-\omega_c$ with
\begin{equation}
\omega_c=n\Omega_H+e\Phi_H.\label{omegac}
\end{equation}
Waves with $\omega<\omega_c$ are superradiant. At $\omega=\omega_c$ the first term of Eq.~\eqref{Pexact} has a double zero at the horizon while $V$ has a simple one, so the coefficient of $R$ in Eq.~\eqref{radial} is finite there and one solution is regular. That solution is the cloud. Equation~\eqref{omegac} is the universal part of the construction: it is the statement that the field co-rotates with the horizon generator, and it has the same form as for Kerr-Newman holes~\cite{Hod2014,Benone2014}. The model enters through $\Omega_H$ and $\Phi_H$, and the Chern-Simons structure of the background shows up in the term $\Omega_HC(r_+)$ of Eq.~\eqref{PhiH}.

It is convenient to use the variable
\begin{equation}
x=\frac{r^2-r_+^2}{r_+^2},\qquad \tau=\frac{r_+^2-r_-^2}{r_+^2},\label{xdef}
\end{equation}
in which $V=x(x+\tau)/(1+x)^2$ by Eq.~\eqref{Delta} and Eq.~\eqref{radial} becomes
\begin{equation}
\frac{d}{dx}\left[x(x+\tau)\frac{dR}{dx}\right]+\left[\mathcal{Q}(x)-\lambda\right]R=\frac{\mu^2r_+^2}{4}(1+x)R,\label{SL}
\end{equation}
\begin{equation}
\mathcal{Q}(x)=\frac{P\,(1+x)^2}{4x(x+\tau)}.\label{Qdef}
\end{equation}
With $\omega=\omega_c$ the function $\mathcal{Q}$ is regular at $x=0$, where it equals $-r_+^2Y_+^2/(r_+^2+4h(r_+))$ with $Y_+=n-eC(r_+)$, and the regular solution starts as $R=1+c_1x+\dots$ with $c_1=-[\mathcal{Q}(0)-\lambda-\mu^2r_+^2/4]/\tau$. For a given hole and given $(n,\ell,e)$, Eq.~\eqref{SL} is a singular Sturm-Liouville problem in which $\mu^2$ is the eigenvalue and $(1+x)$ the weight. Its eigenvalues are ordered as $\mu_0^2>\mu_1^2>\mu_2^2>\dots$, and the eigenfunction of $\mu_N^2$ has $N$ nodes outside the horizon. Only a finite number of them are positive. An existence line is the curve $\mu=\mu_N$ in the plane of the mass and one background parameter, and the threshold of the superradiant instability of a field of mass $\mu$ is the place where that line is crossed.

\section{Landau levels of the far region}\label{isec4}

The far region decides which solutions are admissible, and its structure differs from the asymptotically flat case. At large $u=r^2$ the function $P$ is a quadratic polynomial up to decaying terms,
\begin{equation}
P=-4j^2\wt^2u^2+P_1u+O(1),\qquad \wt=\omega-\frac{\sqrt{3}}{2}e,\label{Pfar}
\end{equation}
\begin{align}
P_1=&\,\wt^2+\left(\sqrt{3}e-8jn\right)\wt+\frac{3e^2}{4}\nonumber\\
&-8j^2(m+3q)\wt^2-8\sqrt{3}j^2(m+q)e\wt.\label{P1}
\end{align}
The leading term is negative, so the solutions behave as $R\sim e^{\pm j|\wt|r^2}$ and do not describe waves. As in Ref.~\cite{Konoplya2011} the admissible solution is the decaying one, which is a Dirichlet condition at infinity. The new element is the shift of the frequency by $\sqrt{3}e/2$. It arises because $C\simeq\sqrt{3}jr^2/2$ grows with radius: the gauge field of the universe is a uniform magnetic field in the planes of rotation, exactly as the rotation is a uniform gravitomagnetic field. A mode of frequency $\omega$ and charge $e$ feels the sum of the two, which is proportional to $j\wt$.

For the G\"odel universe without a hole, $m=q=a=0$, Eq.~\eqref{radial} is solved exactly. In that case $P=-4j^2\wt^2u^2+P_1u-4n^2$ with the first three terms of Eq.~\eqref{P1}, and the solutions regular at the origin and at infinity are
\begin{equation}
R=e^{-j|\wt|u}\,u^{\ell}\,L_N^{(2\ell+1)}\!\left(2j|\wt|u\right),\label{Laguerre}
\end{equation}
with Laguerre polynomials $L_N^{(\alpha)}$, provided
\begin{equation}
\omega^2-\mu^2-8jn\omega+4\sqrt{3}\,ejn=8j|\wt|\left(N+\ell+1\right).\label{levels}
\end{equation}
These are the Landau levels of a charged massive particle in the supersymmetric G\"odel universe~\cite{Drukker2004}. For a neutral massless field with $\omega>0$ they reduce to $\omega=8j(N+\ell+1+n)$, an equally spaced ladder.

A cloud must satisfy two conditions at once. At the horizon its frequency is fixed to $\omega_c$ by Eq.~\eqref{omegac}. In the far region it must sit on a level. When the hole is small compared with the magnetic length $1/\sqrt{j|\wt|}$ the levels are those of Eq.~\eqref{levels}, and the existence lines are given by
\begin{equation}
\mu_N^2\simeq\omega_c^2-8jn\,\omega_c+4\sqrt{3}\,ejn-8j|\wt_c|\left(N+\ell+1\right),\label{landau}
\end{equation}
with $\wt_c=\omega_c-\sqrt{3}e/2$. We refer to Eq.~\eqref{landau} as the Landau estimate. All the dependence on the hole enters through $\Omega_H$ and $\Phi_H$; the level structure belongs to the universe. This is the split between the universal and the model-dependent content of the problem, and Sec.~\ref{isec6} shows that the estimate is accurate well beyond the small-hole regime.

Two consequences can be read off directly. For a neutral massless field the threshold of the mode $(n,\ell,N)$ is
\begin{equation}
n\,\Omega_H=8j\left(N+\ell+1+n\right),\label{threshold}
\end{equation}
with $n$ of either sign and positive frequency. For co-rotating modes, $n>0$, the lowest threshold at fixed $n$ has $\ell=n$ and $N=0$ and lies at $\Omega_H=16j+8j/n$. It decreases with $n$ and accumulates at
\begin{equation}
\Omega_H=16j.\label{acc1}
\end{equation}
For counter-rotating modes, $n<0$ and $\ell=|n|$, the level $\omega=8j(N+1)$ does not depend on $n$. This is the Landau degeneracy. The threshold is then $\Omega_H=-8j(N+1)/|n|$, which accumulates at
\begin{equation}
\Omega_H=0.\label{acc2}
\end{equation}
A hole is therefore free of marginal neutral massless modes only when $0\le\Omega_H\le16j$, up to the corrections to the estimate. Every counter-rotating horizon has marginal modes of sufficiently high $|n|$.

The second consequence concerns charged fields. The confinement rate $j|\wt_c|$ vanishes when
\begin{equation}
\omega_c=\frac{\sqrt{3}}{2}e,\qquad\text{i.e.}\qquad e=e_\ast\equiv\frac{n\,\Omega_H}{\sqrt{3}/2-\Phi_H}.\label{estar}
\end{equation}
At this charge the gravitomagnetic and magnetic effects cancel and the leading term of Eq.~\eqref{Pfar} disappears. The next term is $P_1=3e^2/4=\omega^2$, exactly, for any $m$, $q$ and $j$, so the far equation becomes that of a massive field in flat space, $R\sim\exp(-\sqrt{\mu^2-\omega^2}\,r)$ up to powers. A bound state survives only if
\begin{equation}
\mu>\frac{\sqrt{3}}{2}|e|.\label{bps}
\end{equation}
The ratio in Eq.~\eqref{bps} is the one at which the electric repulsion and the gravitational attraction of a probe balance in this theory. Equation~\eqref{landau} is consistent with this limit, since it gives $\mu_N^2\to3e^2/4$ for every $N$ as $\wt_c\to0$: all existence lines of a given $(n,\ell)$ meet at the deconfinement point.

\section{Numerical schemes and benchmarks}\label{isec5}

Equation~\eqref{SL} is solved by two independent schemes, and their agreement is the basis for every number quoted below. In the first, the semi-infinite range is mapped to a finite interval by $x=Lz/(1-z)$ with $L$ a few times $1/\kappa$, where
\begin{equation}
\kappa=j|\wt_c|\,r_+^2\label{kappa}
\end{equation}
is the decay rate in $x$. The operator is discretized on Chebyshev points with the condition $R=0$ at $z=1$, and the generalized matrix eigenproblem returns the whole tower $\mu_N^2$ at once. The equation itself is imposed at the horizon point, which selects the regular solution. In the second scheme the regular series at the horizon is integrated outward for a trial $\mu^2$ with the exponential growth factored out, and $\mu^2$ is adjusted until the growing far solution is absent. The first scheme has no free initial guess; the second does not use a basis. Table~\ref{tab:cross} compares them. They agree to nine significant figures for nodeless states and to eight for the first excited state. The eigenvalues are stable to that level when the number of collocation points is raised from 120 to 240.

\begin{table*}[t]
\caption{Cloud eigenvalues $\mu_N^2m$ from the two numerical schemes and from the Landau estimate of Eq.~\eqref{landau}, for $j\sqrt{m}=0.03$ and $\ell=n$.}
\label{tab:cross}
\begin{ruledtabular}
\begin{tabular}{ccccccc}
$\hd{q/m}$ & $\hd{a/\sqrt{m}}$ & $\hd{e\sqrt{m}}$ & $\hd{(n,N)}$ & \textbf{Collocation} & \textbf{Shooting} & \textbf{Landau}\\
\hline
$0$ & $0.55$ & $0$ & $(1,0)$ & $0.2084184913$ & $0.2084184913$ & $0.19650$\\
$0$ & $0.55$ & $0$ & $(1,1)$ & $-0.0112098316$ & $-0.0112098313$ & $-0.02695$\\
$0$ & $0.45$ & $0$ & $(2,0)$ & $0.2967877311$ & $0.2967877311$ & $0.28180$\\
$0.3$ & $0.55$ & $0.2$ & $(1,0)$ & $0.2053134589$ & $0.2053134589$ & $0.20458$\\
$0$ & $0.60$ & $-0.3$ & $(1,0)$ & $0.2982324775$ & $0.2982324775$ & $0.26536$\\
\end{tabular}
\end{ruledtabular}
\end{table*}

\begin{figure*}[t]
\centering
\safeincludegraphics[width=0.80\textwidth]{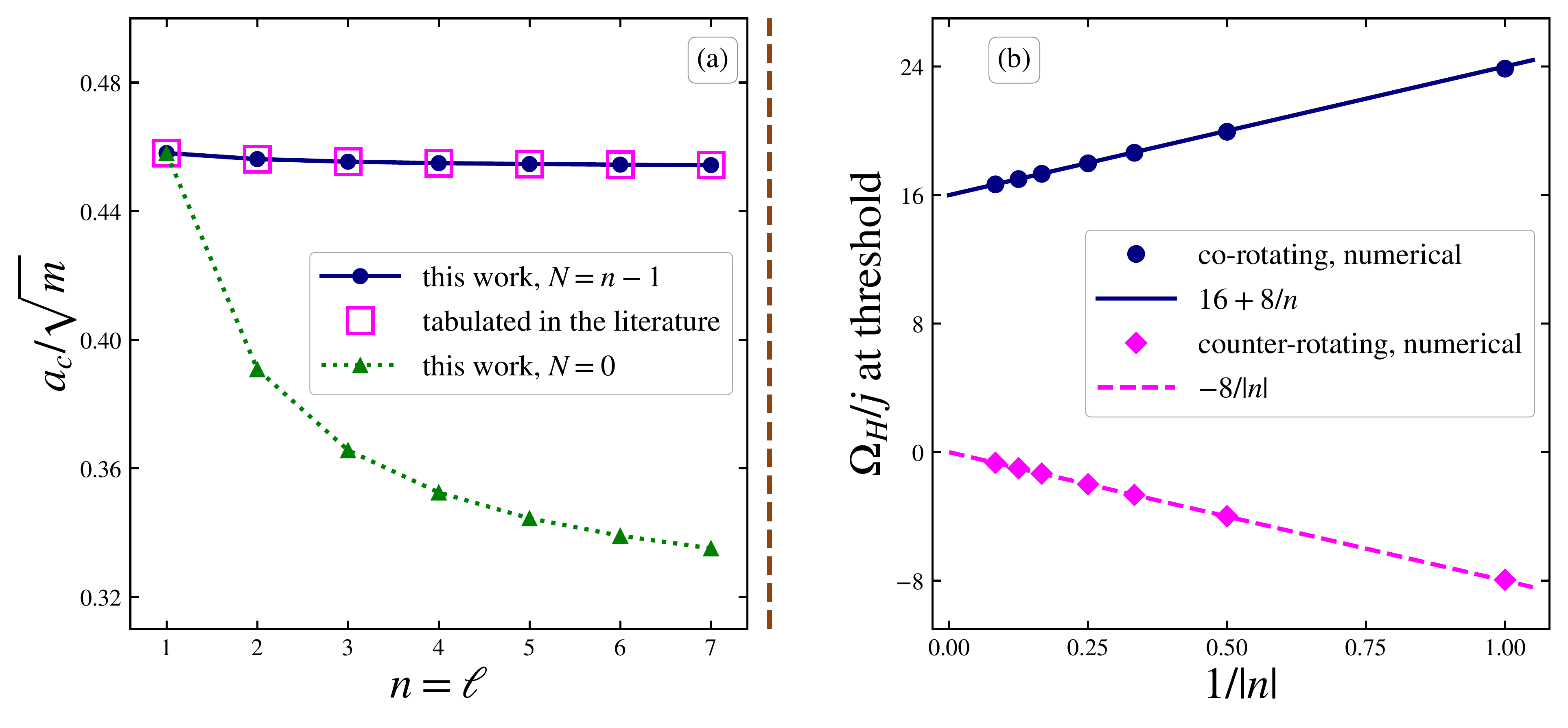}
\caption{Thresholds of neutral massless modes with $\ell=|n|$ for $q=0$ and $j\sqrt{m}=0.03$. (a) Threshold rotation parameter against the azimuthal index: the branch with $N=n-1$ nodes coincides with the tabulated values of Ref.~\cite{Konoplya2011}, while the nodeless branch crosses at lower rotation as $n$ grows. (b) Horizon angular velocity on the nodeless thresholds against $1/|n|$ for both senses of rotation, compared with the Landau lines of Eq.~\eqref{threshold}. The intercepts at $1/|n|=0$ are the accumulation values $16j$ and $0$.}
\label{fig:bench}
\end{figure*}

The benchmark is the table of thresholds in Ref.~\cite{Konoplya2011}, obtained there from a continued-fraction search for the point where the real part of the co-rotating frequency of a neutral massless mode changes sign, for $m=1$, $q=0$, $j=0.03$ and $\ell=n=1,\dots,7$. In our language those are the values $a_c$ at which $\mu_N^2=0$. Table~\ref{tab:bench} lists them. The seven published values are reproduced to five digits, the last digit differing by at most one unit, and the comparison identifies the branch: the published threshold of index $n$ is the cloud with $N=n-1$ nodes. For $n=1$ this is the nodeless state. For $n\ge2$ the nodeless state reaches $\mu_0^2=0$ at a smaller rotation, given in the fourth column. Both sets follow Eq.~\eqref{threshold}: the published branch has $N+\ell+1+n=3n$, hence $\Omega_H=24j$ for every $n$, which explains why those thresholds nearly coincide, whereas the nodeless branch has $\Omega_H=16j+8j/n$. Figure~\ref{fig:bench}(a) displays the three sets.

\begin{table}[b]
\caption{Threshold rotation $a_c/\sqrt{m}$ of neutral massless modes with $\ell=n$ for $q=0$ and $j\sqrt{m}=0.03$. The second column is the branch with $N=n-1$ nodes, the third the values tabulated in Ref.~\cite{Konoplya2011}, the fourth the nodeless branch, and the fifth the horizon angular velocity on the nodeless threshold.}
\label{tab:bench}
\begin{ruledtabular}
\begin{tabular}{ccccc}
$\hd{n}$ & $\hd{N=n-1}$ & \textbf{Ref.~\cite{Konoplya2011}} & $\hd{N=0}$ & $\hd{\Omega_H/j}$\\
\hline
$1$ & $0.45808$ & $0.45809$ & $0.45808$ & $23.865$\\
$2$ & $0.45619$ & $0.45619$ & $0.39081$ & $19.939$\\
$3$ & $0.45538$ & $0.45539$ & $0.36560$ & $18.630$\\
$4$ & $0.45494$ & $0.45494$ & $0.35247$ & $17.976$\\
$5$ & $0.45466$ & $0.45466$ & $0.34443$ & $17.584$\\
$6$ & $0.45446$ & $0.45447$ & $0.33900$ & $17.322$\\
$7$ & $0.45432$ & $0.45432$ & $0.33509$ & $17.135$\\
\end{tabular}
\end{ruledtabular}
\end{table}

\section{Existence lines and cloud structure}\label{isec6}

This section collects the numerical results and reads them against the Landau estimate. We set $m=1$ and $j=0.03$ throughout and take $\ell=n=1$ unless stated otherwise.

\begin{figure*}[t]
\centering
\safeincludegraphics[width=0.98\textwidth]{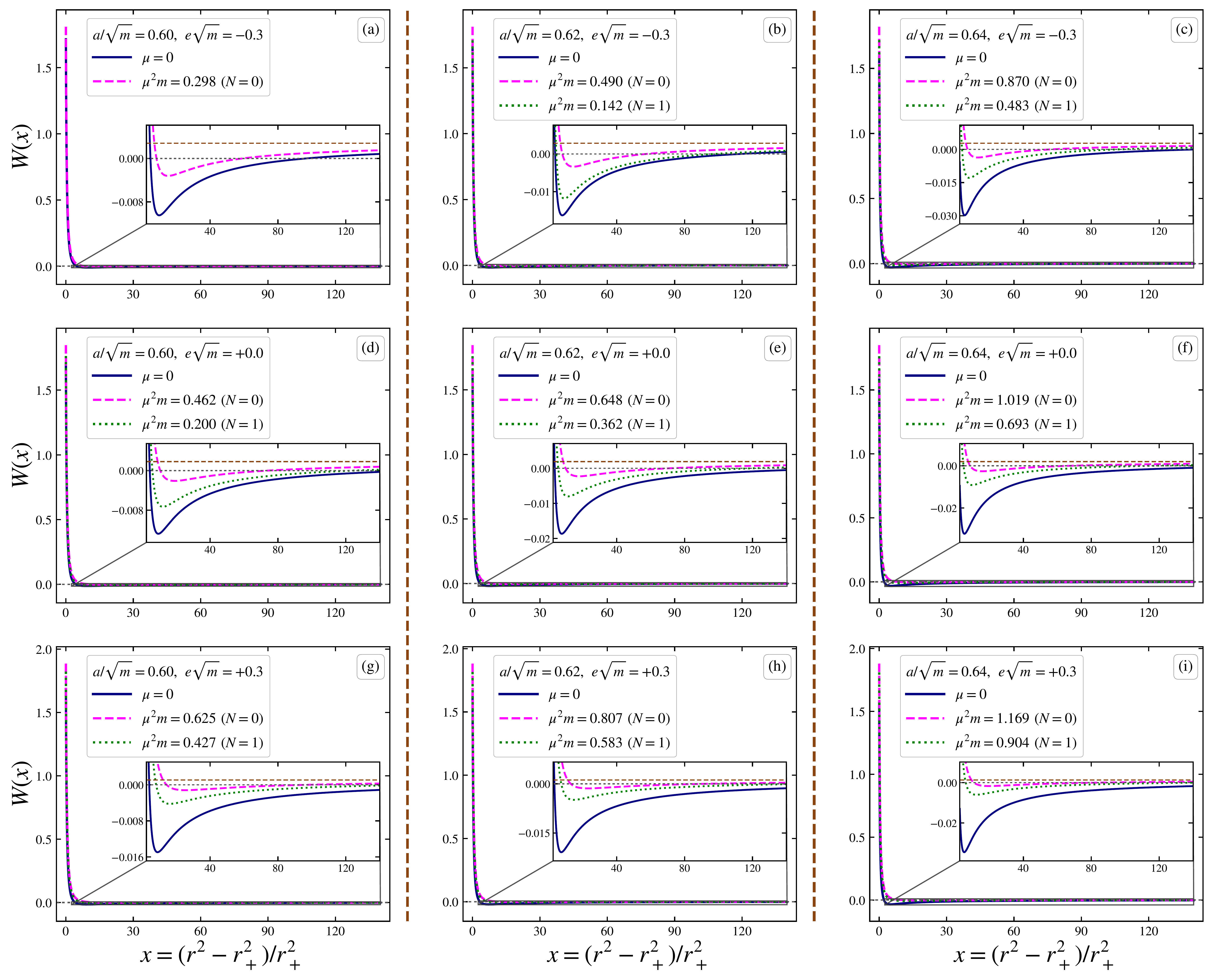}
\caption{Confining function $W(x)$ of Eq.~\eqref{W} for the neutral hole with $j\sqrt{m}=0.03$ and $\ell=n=1$. Rows correspond to the field charges $e\sqrt{m}=-0.3$, $0$, $0.3$ and columns to $a/\sqrt{m}=0.60$, $0.62$, $0.64$. In each panel the solid curve is the massless field and the other curves use the eigenvalues $\mu_N^2$ of the bound states that exist for that hole. The insets enlarge the region $x>2.5$, where the field oscillates wherever $W<0$; the horizontal dashed level in each inset is the constant $\kappa^2$ that all curves approach at large $x$, which is the confinement by the universe.}
\label{fig:conf}
\end{figure*}

The function that confines the cloud is shown in Fig.~\ref{fig:conf}. Writing Eq.~\eqref{SL} as $[x(x+\tau)R']'=(1+x)^2W\,R$ defines
\begin{equation}
W(x)=-\frac{\mathcal{Q}(x)-\lambda-\mu^2r_+^2(1+x)/4}{(1+x)^2},\label{W}
\end{equation}
which tends to $\kappa^2$ at large $x$. The field oscillates where $W<0$ and decays where $W>0$. For the massless field the allowed region is a wide well that reaches out to $x\sim10^2$, far outside the hole, and the mass term raises the well and narrows it. The well deepens with rotation and, at fixed rotation, with positive field charge, the direction in which $\wt_c$ and the asymptotic level $\kappa^2$ decrease toward the deconfinement charge of Eq.~\eqref{estar}. Its minimum sits near $x\simeq10$, that is, at about three horizon radii, and its depth is two orders of magnitude below the value of $W$ on the horizon, which is why the insets are needed to see it.

\begin{figure*}[t]
\centering
\safeincludegraphics[width=0.80\textwidth]{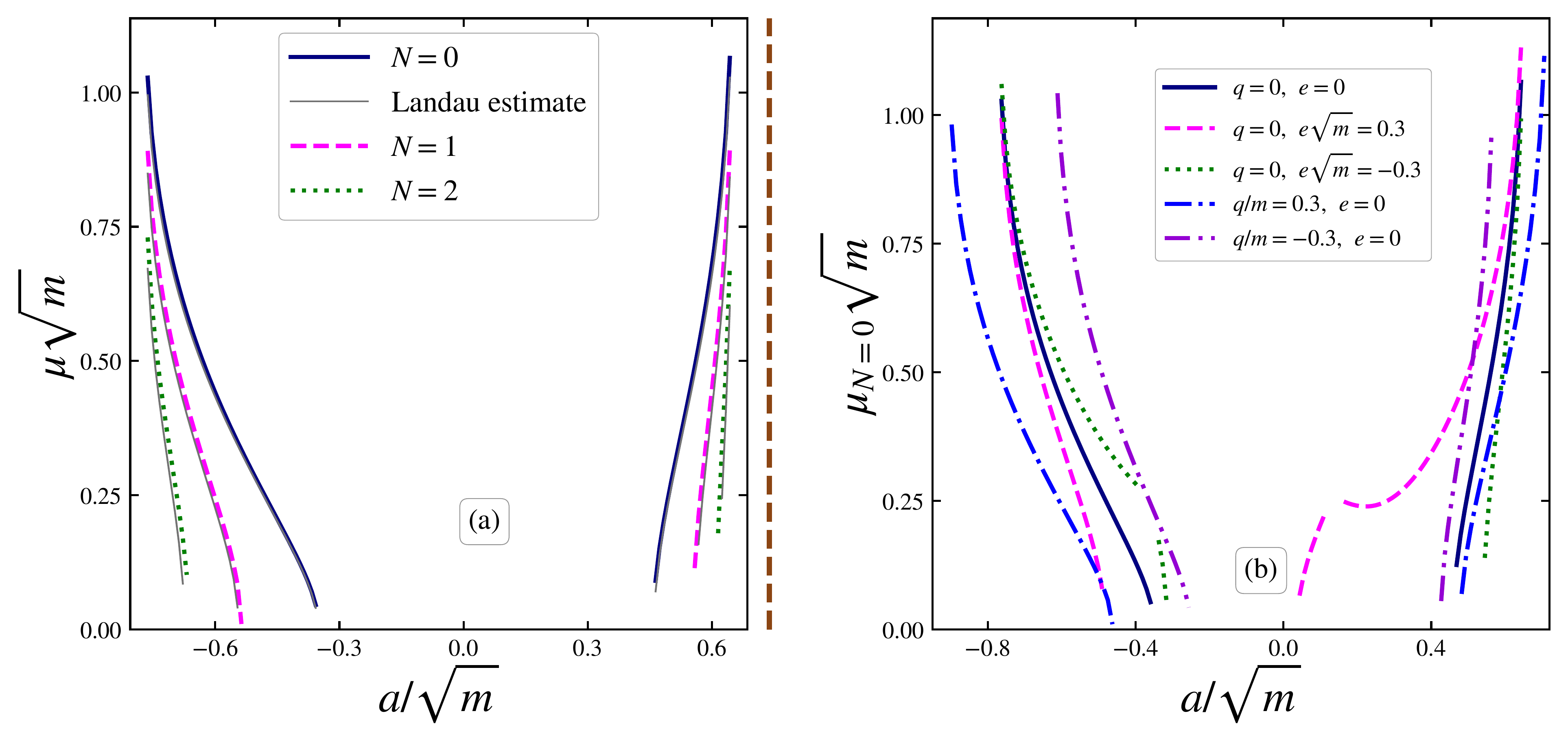}
\caption{Existence lines of clouds with $\ell=n=1$ for $j\sqrt{m}=0.03$. (a) Cloud mass against rotation parameter for $N=0,1,2$ nodes on the neutral hole with a neutral field; the thin gray curves are the Landau estimate of Eq.~\eqref{landau}. The branch at negative $a$ belongs to counter-rotating horizons. (b) Nodeless lines for different charges of the field and of the hole. A field of mass $\mu$ is superradiantly unstable on the side of each line where the line lies above $\mu$.}
\label{fig:lines}
\end{figure*}

The existence lines are shown in Fig.~\ref{fig:lines}. Panel (a) gives $\mu_N$ for $N=0,1,2$ on the neutral hole and a neutral field, over the whole range of the rotation parameter in which the horizon is regular. Each line starts at a threshold where $\mu_N=0$ and rises toward the extremal end. On the co-rotating side the nodeless line starts at $a_c=0.45808$, and the excited lines start later. On the counter-rotating side the nodeless line starts at $a_c=-0.34973$, where $\Omega_H=-7.94\,j$, close to the value $-8j$ of Eq.~\eqref{threshold}. Between the two thresholds no cloud with $n=\pm1$ exists. The thin gray curves are the Landau estimate, Eq.~\eqref{landau}. It follows the numerical lines over the full range. The offset in $\mu_N^2m$ is a few hundredths over most of each line and grows to about $0.08$ at the extremal ends, where $\mu_N^2m$ itself is of order one and the hole is no longer small on the magnetic scale. Panel (b) shows how the charges move the nodeless line. A field charge $e\sqrt{m}=-0.3$ moves the co-rotating threshold from $a_c=0.458$ to $0.539$. The opposite charge has a much larger effect: the line of $e\sqrt{m}=0.3$ extends down to $a_c=0.036$, because it passes through the deconfinement point of Eq.~\eqref{estar}, which for this charge lies at $a=0.133$. There the mass equals $\sqrt{3}e/2=0.26/\sqrt{m}$, as Eq.~\eqref{bps} requires, and the short gap in the curve is the strip in which the far decay is too slow for our schemes. The charge of the hole acts mainly through the change of the horizon quantities of Fig.~\ref{fig:horizon}.

\begin{figure}[t]
\centering
\safeincludegraphics[width=0.98\columnwidth]{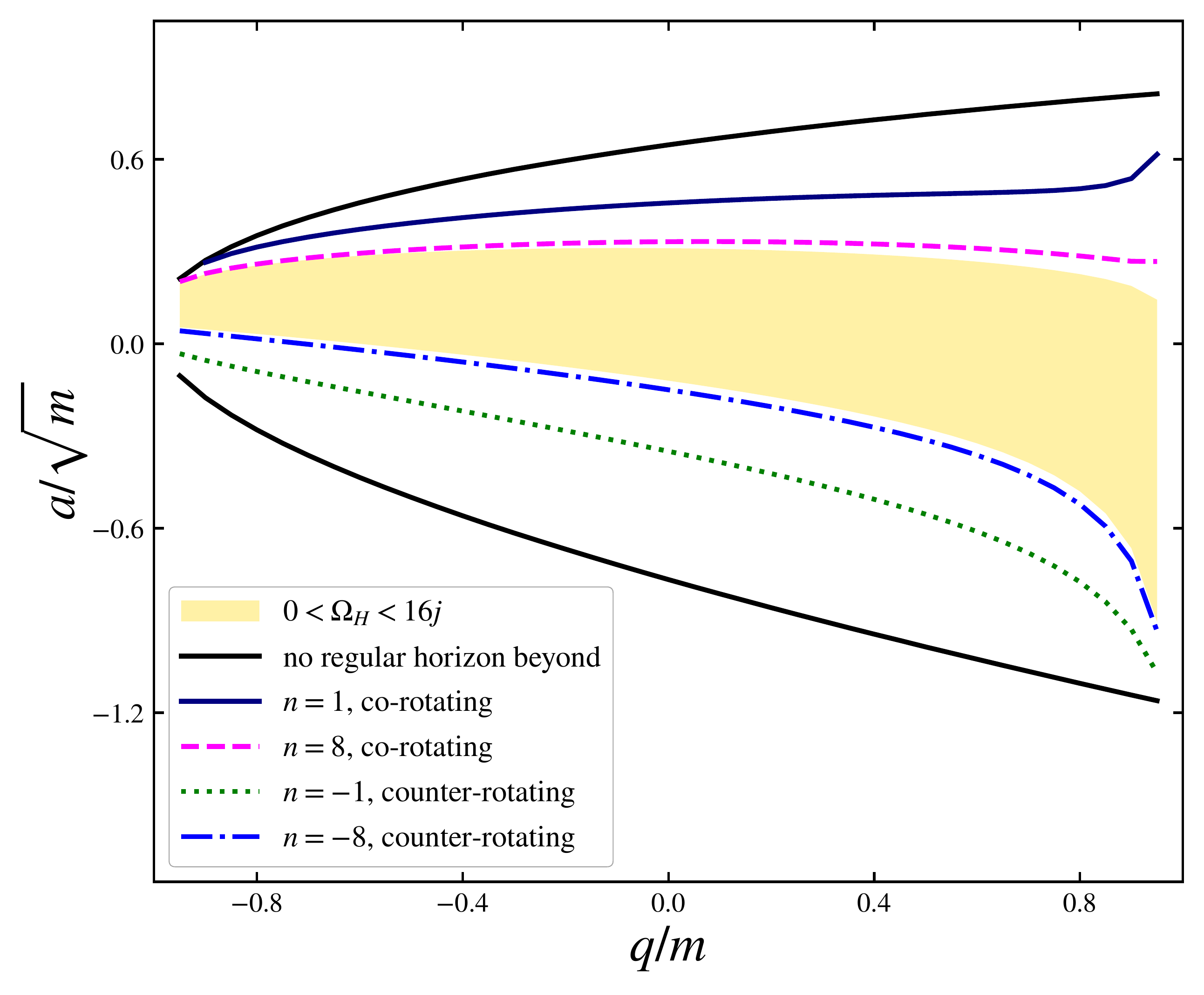}
\caption{Thresholds of nodeless neutral massless modes in the plane of black hole charge and rotation for $j\sqrt{m}=0.03$. Holes exist with a regular horizon between the two solid black curves. The lines with $|n|=1$ bound the domain without marginal modes of lowest index; the lines with $|n|=8$ lie inside them. The shaded band is $0<\Omega_H<16j$, the limit of both families for large $|n|$ according to Eqs.~\eqref{acc1} and \eqref{acc2}.}
\label{fig:qa}
\end{figure}

The accumulation of thresholds predicted in Sec.~\ref{isec4} is confirmed in Fig.~\ref{fig:bench}(b). For co-rotating modes the numerical values of $\Omega_H/j$ on the nodeless threshold are $23.865$, $19.939$, $18.630$, $17.976$, $17.322$, $16.995$ and $16.668$ for $n=1,2,3,4,6,8,12$, against $16+8/n$ from Eq.~\eqref{threshold}. For counter-rotating modes they are $-7.941$, $-3.983$, $-2.658$, $-1.995$, $-1.331$ and $-0.999$ for $|n|=1,2,3,4,6,8$, against $-8/|n|$. In both cases the numerical points lie on the Landau lines within the size of the symbols, and the agreement improves with $|n|$. The published instability region of Ref.~\cite{Konoplya2011} was drawn from the branch that crosses at $\Omega_H\simeq24j$ and, for negative rotation, from the mode with $|n|=1$. The nodeless modes of higher index become marginal earlier on both sides. Figure~\ref{fig:qa} shows what this means in the plane of charge and rotation. The thresholds with $|n|=8$ lie well inside those with $|n|=1$, and they approach the shaded band $0<\Omega_H<16j$, which is the only region that stays free of marginal neutral massless modes as $|n|\to\infty$. The band is not symmetric under a change of sign of $a$ or of $q$, and it widens toward positive charge. We stress that the statement concerns the existence of marginal modes. The growth rates of the unstable modes just beyond a high-$|n|$ threshold are not computed here; for $n=1$ they are already as small as $10^{-6}/\sqrt{m}$~\cite{Konoplya2011}, and they are expected to fall quickly with $|n|$ because the modes are localized far from the hole.

\begin{figure*}[t]
\centering
\safeincludegraphics[width=0.80\textwidth]{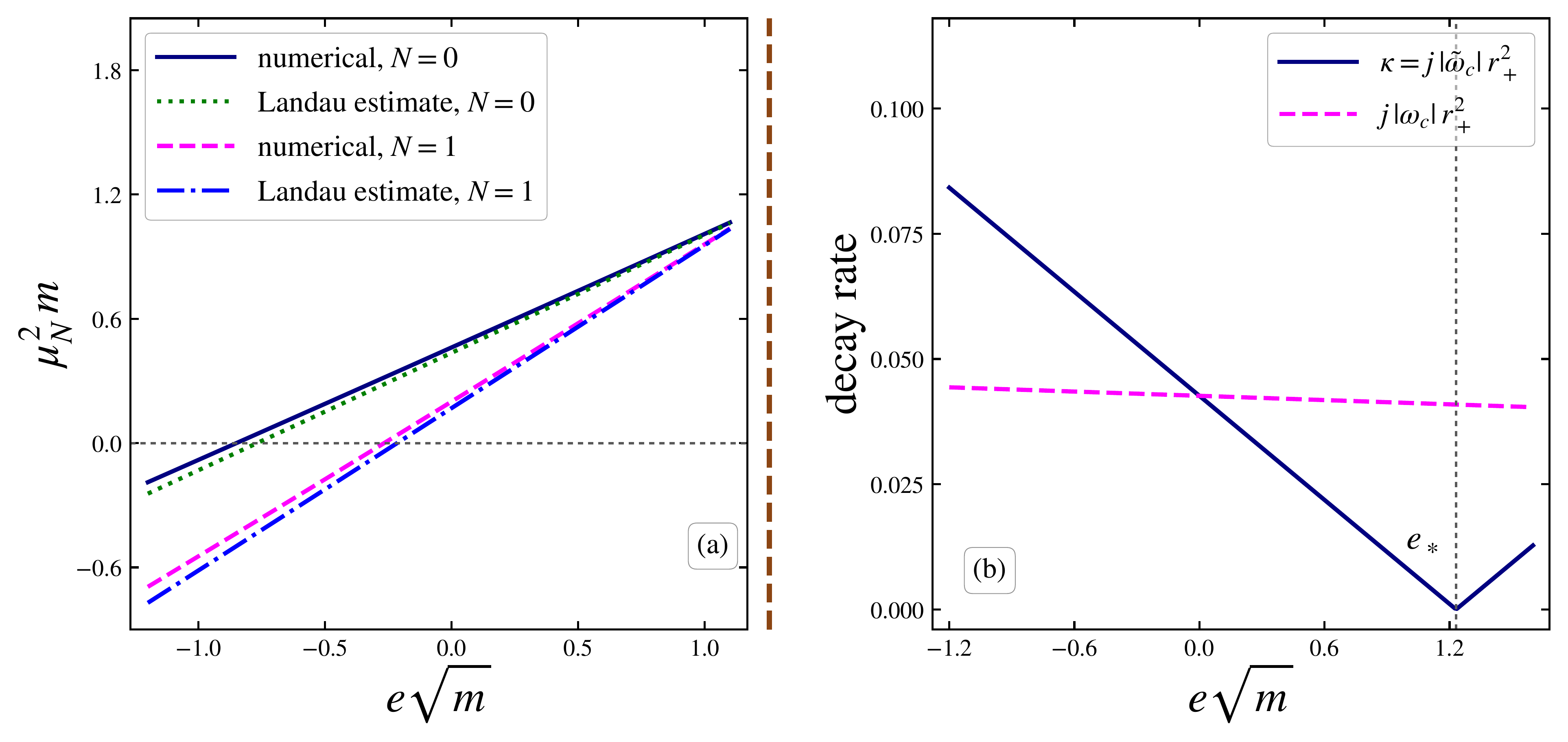}
\caption{Effect of the field charge on clouds with $\ell=n=1$ around the neutral hole with $a/\sqrt{m}=0.60$ and $j\sqrt{m}=0.03$. (a) Eigenvalues $\mu_N^2$ of the nodeless and first excited states from the numerical solution and from the Landau estimate of Eq.~\eqref{landau}. (b) Decay rate $\kappa$ of the far solution and the rate a neutral field of the same frequency would have. The former vanishes at the deconfinement charge $e_\ast$, marked by the vertical line, where the magnetic and gravitomagnetic fields of the universe cancel for the mode.}
\label{fig:charge}
\end{figure*}

The dependence on the field charge is examined in Fig.~\ref{fig:charge} for the neutral hole with $a=0.60$. Panel (a) shows $\mu_N^2$ for $N=0,1$ together with the Landau estimate. Both grow almost linearly with $e$, and the numerical values at $e\sqrt{m}=-0.6$, $0$ and $0.6$ are $\mu_0^2m=0.1354$, $0.4616$ and $0.7897$ against $0.0953$, $0.4356$ and $0.7769$ from Eq.~\eqref{landau}. The estimate improves toward positive charge, which is the direction in which the magnetic length grows and the hole becomes small on that scale. Panel (b) shows the decay rate $\kappa$ of Eq.~\eqref{kappa} together with the rate $j|\omega_c|r_+^2$ that a neutral field of the same frequency would have. The first falls linearly and vanishes at $e_\ast\sqrt{m}=1.231$, the deconfinement charge of Eq.~\eqref{estar} for this hole, while the second barely changes. As $e\to e_\ast$ the cloud spreads over an ever larger region and its mass approaches the value of Eq.~\eqref{bps}. The two schemes of Sec.~\ref{isec5} both require a finite $\kappa$, so we do not push them closer than $\kappa\simeq0.0015$ to the deconfinement point; at $\kappa=0.0097$ they still agree to five figures or better, and the first two eigenvalues are already within $0.05/m$ of each other, on their way to the common limit.

\begin{figure}[t]
\centering
\safeincludegraphics[width=0.98\columnwidth]{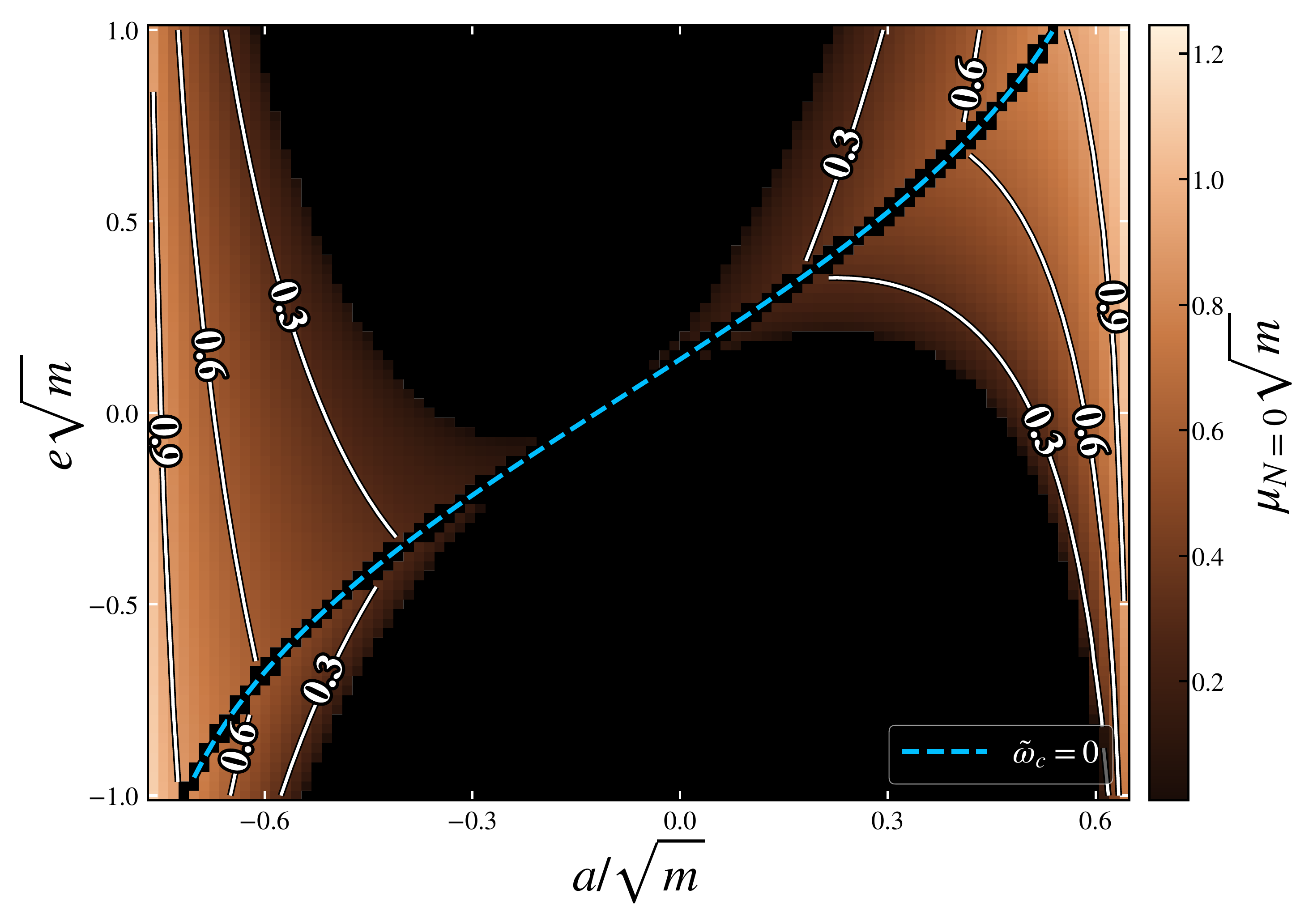}
\caption{Mass of the nodeless cloud with $\ell=n=1$ in the plane of rotation parameter and field charge, for $q=0$ and $j\sqrt{m}=0.03$. Black regions have no bound state with positive $\mu^2$. White contours are lines of constant $\mu\sqrt{m}$. The dashed curve is the deconfinement condition $\wt_c=0$ of Eq.~\eqref{estar}; in a thin strip around it the far decay is too slow for the numerical schemes and no value is shown.}
\label{fig:map}
\end{figure}

A global view is given in Fig.~\ref{fig:map}, which shows the mass of the nodeless cloud over the plane of rotation parameter and field charge. Clouds exist in the colored region. Its edges toward the black area are the thresholds of the massless charged field. For the neutral field the co-rotating and counter-rotating domains are separated by the interval $-0.350<a/\sqrt{m}<0.458$, but a charged field connects them: the dashed curve is the deconfinement condition $\wt_c=0$, and bound states exist on both sides of it. Along that curve the mass tends to $\sqrt{3}|e|/2$ from either side, so the curve passes through the gap at $e=0$ with vanishing mass and carries clouds of growing mass as $|e|$ increases.

\begin{figure*}[t]
\centering
\safeincludegraphics[width=0.98\textwidth]{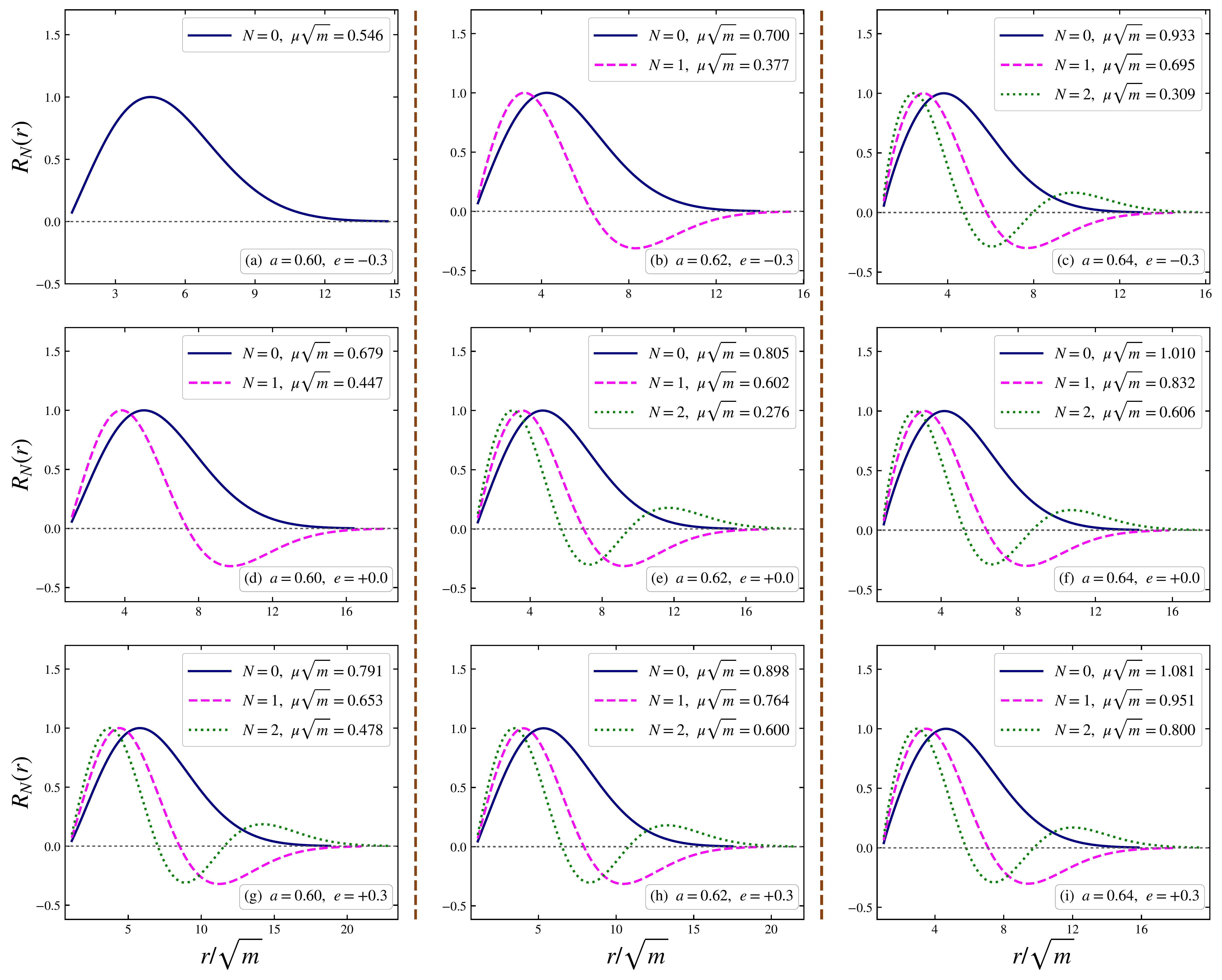}
\caption{Radial functions of the clouds with $\ell=n=1$ around the neutral hole with $j\sqrt{m}=0.03$, normalized to unit maximum. Rows correspond to $e\sqrt{m}=-0.3$, $0$, $0.3$ and columns to $a/\sqrt{m}=0.60$, $0.62$, $0.64$. Each panel shows the bound states with positive $\mu^2$, labeled by their node number and mass. The curves start at the horizon with a finite value and slope and decay as $e^{-j|\wt_c|r^2}$.}
\label{fig:profiles}
\end{figure*}

The radial structure of the clouds is shown in Fig.~\ref{fig:profiles}. The functions are finite on the horizon, as required, and they extend to radii of order ten times the horizon radius. The nodeless state has a single maximum well outside the hole. The number of bound states with positive $\mu^2$ grows with rotation: at $a=0.60$ two states exist for the neutral field, and at $a=0.64$ four, of which the three with the fewest nodes are drawn; the fourth has $\mu_3^2m=0.04$. The field charge changes the extent of the cloud in the way expected from $\kappa$: positive charge, which lowers $\kappa$, pushes the maximum outward and lengthens the tail.

\begin{figure*}[t]
\centering
\safeincludegraphics[width=0.98\textwidth]{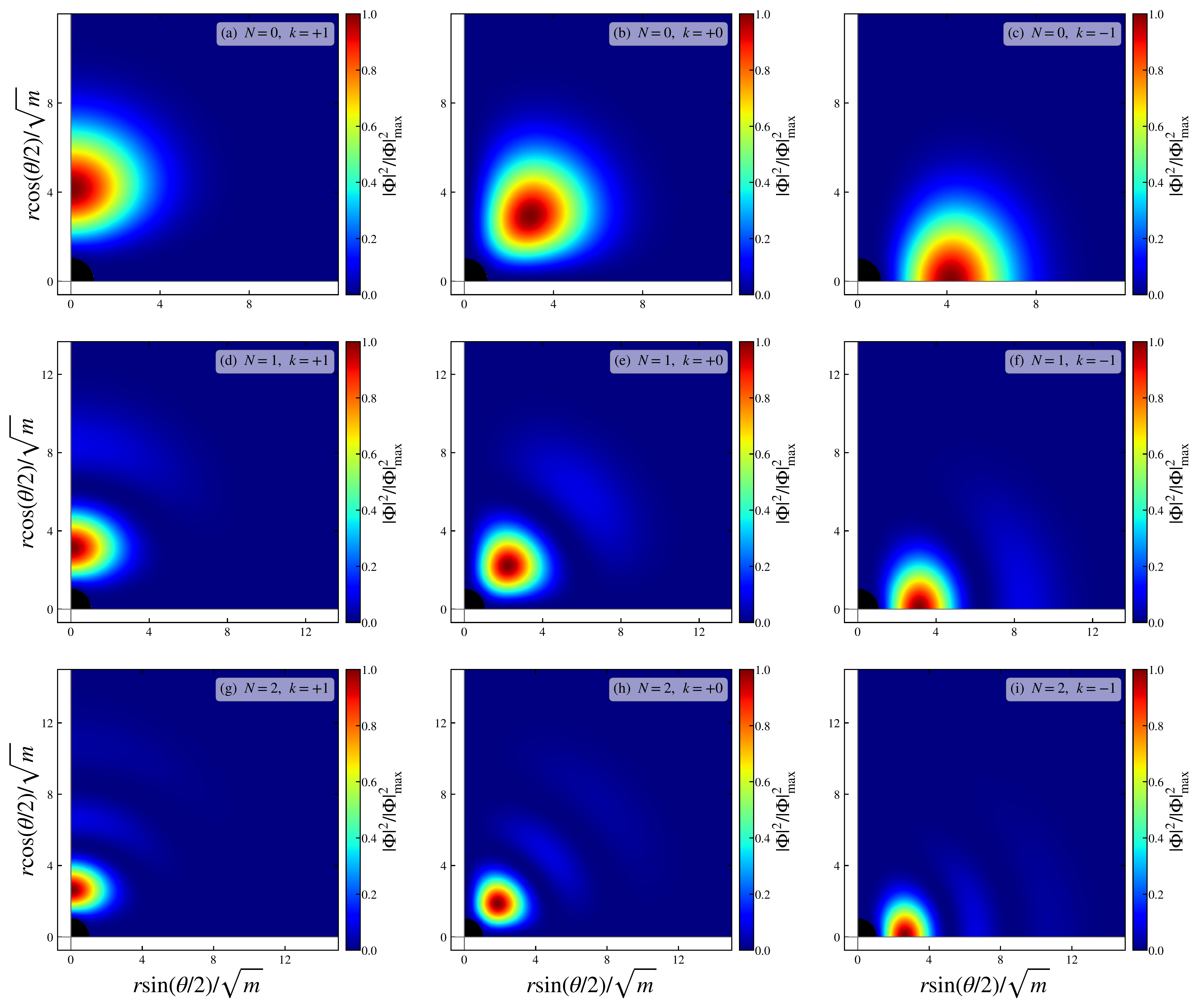}
\caption{Normalized density $|\Phi|^2$ of neutral clouds with $\ell=n=1$ around the neutral hole with $a/\sqrt{m}=0.64$ and $j\sqrt{m}=0.03$, in the quadrant spanned by the radii in the two planes of rotation. Rows correspond to $N=0,1,2$ nodes and columns to $k=1$, $0$, $-1$. The black quarter disk is the black hole. Both radii are non-negative, so the quadrant is the whole space and the thin gray lines mark its edges. The clouds with $k=\pm1$ have their maximum on one of these edges, where the other radius vanishes: each is a ring lying in a single plane of rotation, while the $k=0$ cloud vanishes on both edges and is spread between the planes. The radial rings follow the node number.}
\label{fig:density}
\end{figure*}

Figure~\ref{fig:density} shows where the clouds sit in space. In five dimensions with equal spins the natural coordinates are the radii $r\sin(\theta/2)$ and $r\cos(\theta/2)$ in the two orthogonal planes of rotation. The index $k$ does not affect the radial function for $\ell=n=1$, but it decides the angular distribution through Eq.~\eqref{Ssol}: for $k=1$ the cloud lies along one plane, for $k=-1$ along the other, and for $k=0$ it is spread between them. The node number adds rings in the radial direction. In all cases the density is small near the horizon and largest at a few horizon radii, which is the reason the Landau levels of the empty universe describe the spectrum so well.

\section{Physical scales}\label{isec7}

The results above are statements about a solution of five-dimensional supergravity, and they do not translate into a prediction for a detector. It is still useful to say which measured quantities set the scales at which the ingredients of the problem have been tested. Rotation of the universe is constrained by the cosmic microwave background: a shear-free rotation of a flat universe is limited to less than $10^{-9}\,\mathrm{rad\,yr^{-1}}$ at last scattering~\cite{Su2009}, later analyses that combine the microwave background with late-time data continue to prefer no rotation~\cite{Benetti2026}, and vorticity modes can be searched for independently with secondary anisotropies~\cite{Coulton2023}. If the window of Eqs.~\eqref{acc1} and \eqref{acc2} is read with $j$ of that order, any horizon that rotates at a rate set by its own size lies far outside it, while the magnetic length that fixes the size of the clouds is then of cosmological extent and the associated growth times are correspondingly long. Five-dimensional rotating holes of microscopic size are the objects of collider searches for strong gravity~\cite{Landsberg2004,Gingrich2007}, where superradiant amplification in a confining setup and the imprint of rotation on the decay products have been discussed~\cite{Lee2012,Sampaio2012}. The searches exclude production thresholds up to $7.8$~TeV for a fundamental scale of $2$~TeV with two extra dimensions and up to $7.4$~TeV for $5$~TeV with six~\cite{ATLAS2016}, improving on earlier limits~\cite{ATLAS2012}. Those limits apply to flat extra dimensions numbering two to six, so they do not constrain a five-dimensional G\"odel background; they fix only the energy, of order TeV, at which the frequencies $\omega_c\sim n\Omega_H$ of clouds around such holes would lie. The exercise shows where data exist and where the present model stops, and we draw no further conclusion from it.

\section{Conclusions}\label{isec8}

We have studied the stationary bound states of a charged massive scalar field around the charged rotating black hole of five-dimensional minimal supergravity immersed in the G\"odel universe. The radial equation was written in a form, Eq.~\eqref{Pexact}, in which the superradiant bound appears as a perfect square at the horizon and gives the synchronization frequency $\omega_c=n\Omega_H+e\Phi_H$ with a potential that contains the gauge field of the universe. The far region was shown to be a Landau problem in which rotation and gauge field act together through the shifted frequency $\omega-\sqrt{3}e/2$. A cloud exists where the synchronization frequency coincides with a Landau level, and this gives the algebraic estimate of Eq.~\eqref{landau} for every existence line. The estimate separates the universal content, which is the synchronization at the horizon and the level structure of the universe, from the model-dependent content, which is carried by the horizon angular velocity and potential.

Three results follow. The thresholds of neutral massless modes obey $n\Omega_H=8j(N+\ell+1+n)$, so the nodeless thresholds accumulate at $\Omega_H=16j$ for co-rotating modes and at $\Omega_H=0$ for counter-rotating ones, and marginal modes are absent only in the window between these values. The mass of a cloud is not what binds it; the mass selects which hole supports a given state, and only a finite number of states have positive mass squared. A charged field loses its confinement when $\omega_c=\sqrt{3}e/2$, where the far equation reduces to that of flat space and a bound state requires $\mu>\sqrt{3}|e|/2$.

The checks behind these statements are the following. The background was verified to solve the field equations, and the identities used in the derivation were confirmed in two computer algebra systems. The seven thresholds tabulated in the literature for the neutral rotating case were reproduced to five digits, and the exact Laguerre solutions of the empty universe were recovered. The two numerical schemes agree to nine significant figures for nodeless states and to eight for excited ones, and the Landau estimate agrees with them to within a tenth in $\mu^2m$ over the parameter range explored, and to a few hundredths away from extremality. The analysis treats a test scalar on a fixed background in the frequency domain, with a Dirichlet condition in the region that contains closed timelike curves; it locates marginal modes and does not compute growth rates, backreaction, or the time evolution, and it supports no observational claim.

In the near future, we plan to compute the growth rates of the unstable modes on both sides of the high-index thresholds, to quantify how fast the instability weakens as the accumulation values are approached. The corrections to the Landau estimate can be organized as an expansion in the ratio of the horizon area to the magnetic area, and its first term should account for the small offsets seen here. The deconfinement point deserves a separate treatment with a method that does not rely on exponential decay, including the question of whether the mass bound found there is saturated by a normalizable state. Finally, the clouds are the linear seeds of hairy solutions, and constructing G\"odel black holes with synchronized charged scalar hair would show whether the mass gap known for asymptotically flat five-dimensional holes persists once the universe rotates.

\section*{Author Contributions}
\.{I}.S. and C.B. contributed equally to the conception of the study and the analytical derivations. \.{I}.S. performed the numerical computations, prepared the figures, and wrote the manuscript. Both authors discussed the results and approved the final version.

\section*{Data Availability}
No new observational data were generated in this work. The computational worksheets that reproduce the results are available from the authors upon reasonable request.

\begin{acknowledgments}
\.{I}.S. is grateful to EMU, T\"{U}B\.{I}TAK, ANKOS, and SCOAP3 for their support and acknowledges the networking support of COST Actions CA18108, CA22113, CA21106, CA23130, CA23115, and CA21136.
\end{acknowledgments}

\bibliographystyle{apsrev4-2}
\IfFileExists{ref.bib}{\bibliography{ref}}{\section*{References}\noindent\textit{Bibliography database ref.bib was not supplied. Restore it to resolve citations.}}

\end{document}